\documentclass[aps,prl,reprint,superscriptaddress,amsmath,floatfix]{revtex4-2}

\usepackage{graphicx}
\usepackage[colorlinks=true,linkcolor=black,citecolor=blue,urlcolor=blue]{hyperref}
\usepackage{dcolumn}
\usepackage{bm}

\newcommand{\vc}[1]{\boldsymbol{#1}}

\begin{document}

\title{Orbital-selective Scanning Tunneling Spectroscopy of Bilayer Nickelate Superconductors}

\author{Hangbing Chu}
\affiliation{National Laboratory of Solid State Microstructures and School of Physics, Nanjing University, Nanjing 210093, China}
\affiliation{Collaborative Innovation Center of Advanced Microstructures, Nanjing University, Nanjing 210093, China}

\author{Haiying Shen}
\affiliation{National Laboratory of Solid State Microstructures and School of Physics, Nanjing University, Nanjing 210093, China}
\affiliation{Collaborative Innovation Center of Advanced Microstructures, Nanjing University, Nanjing 210093, China}

\author{Zongzheng Du}
\affiliation{State Key Laboratory of Quantum Functional Materials, Department of Physics, Guangdong Provincial Key Laboratory of Topological Matter, and Guangdong Basic Research Center of Excellence for Quantum Science, Southern University of Science and Technology (SUSTech), Shenzhen 518055, China}
\affiliation{Quantum Science Center of Guangdong-Hong Kong-Macao Greater Bay Area (Guangdong), Shenzhen 518045, China}

\author{Giniyat Khaliullin}
\affiliation{Max Planck Institute for Solid State Research, Heisenbergstrasse 1, D-70569 Stuttgart, Germany}

\author{Huimei Liu}
\email{huimeiliu@nju.edu.cn}
\affiliation{National Laboratory of Solid State Microstructures and School of Physics, Nanjing University, Nanjing 210093, China}
\affiliation{Collaborative Innovation Center of Advanced Microstructures, Nanjing University, Nanjing 210093, China}

\author{Xiangang Wan}
\affiliation{National Laboratory of Solid State Microstructures and School of Physics, Nanjing University, Nanjing 210093, China}
\affiliation{Collaborative Innovation Center of Advanced Microstructures, Nanjing University, Nanjing 210093, China}

\begin{abstract}
Recent scanning tunneling spectroscopy measurements on superconducting
bilayer nickelate films reveal pronounced two-gap structures with strongly
sample-dependent spectral weights. Here we
study the tunneling spectrum of bilayer nickelates within the
triplon-mediated pairing model. The exchange of interlayer singlet--triplet
excitations generates interband pairing between the bonding $\beta$ and
antibonding $\alpha$ bands, leading to an $s_\pm$ superconducting state
with momentum-dependent gaps. 
A characteristic consequence of the interband pairing is an inverse
relation between the gap magnitude and the band density of states (DOS):
the larger-DOS $\beta$ band carries the smaller gap, whereas the
smaller-DOS $\alpha$ band carries the larger gap. 
For the representative parameters considered here, the larger-DOS $\beta$ band produces the stronger coherence peak in the tunneling spectra. In general, however, the relative peak heights in the total spectrum are governed not only by the DOS of the two bands, but also by orbital-selective tunneling into the $d_{x^2-y^2}$ and $d_{3z^2-r^2}$ components of the wavefunctions. Varying the orbital selectivity can change the relative peak heights without changing the superconducting gap hierarchy.
Specifically, the preferential tunneling into the out-of-plane oriented $d_{3z^2-r^2}$ orbital enhances the relative visibility of a peak associated by the conduction band that contains a larger admixture of $d_{3z^2-r^2}$ orbital.   
Our results establish a direct connection between the characteristic
gap hierarchy of the triplon-mediated pairing state and the tunneling spectrum. 
\end{abstract}

\date{\today}
\maketitle

\section{I. Introduction}

The discovery of superconductivity in pressurized La$_3$Ni$_2$O$_{7-\delta}$~\cite{Sun23a,Wan24} and its subsequent realization at ambient pressure in epitaxially strained bilayer nickelate films~\cite{Ko25,Zho25} have stimulated extensive experimental and theoretical research. Recent studies have addressed the roles of oxygen defects~\cite{Jia26}, interlayer hybridization~\cite{Zha26}, and strain-induced changes in the electronic and magnetic states~\cite{Yi25,Bha25}, while correlated normal-state calculations have identified dynamical interlayer singlet correlations~\cite{Lab26}. Broader overviews are available in Refs.~\cite{Pup26,Wan24b,Qiu26a}.
The superconducting gap structure provides direct constraints on the paired electronic states. Recent scanning tunneling microscopy (STM) and spectroscopy measurements have revealed pronounced superconducting gap features in bilayer nickelate thin films~\cite{Fan26,Wan26,Lia26}. The reported spectra differ in their characteristic energy scales and line shapes, motivating an analysis of how the band structure, superconducting gaps, and orbital-dependent tunneling matrix elements contribute to the measured response.

Recently, a novel pairing mechanism for
superconductivity in bilayer nickelates has been proposed~\cite{Kha26,Liu26}. In this
model, the predominantly $d_{3z^2-r^2}$ local moments form interlayer
singlets, and virtual singlet--triplet excitations (triplons) mediate interband
pairing between the bonding $\beta$ and antibonding $\alpha$ conduction
bands. The resulting superconducting state has an interband $s_\pm$
structure with momentum-dependent gaps. A special feature of
the interband pairing is an inverse relation between the gap magnitude
and the band density of states: the larger-DOS $\beta$ band carries the
smaller gap, whereas the smaller-DOS $\alpha$ band carries the larger
gap \cite{Liu26}. This relation provides a characteristic connection between the
pairing mechanism and the band-resolved superconducting spectrum.

Here we study how this superconducting state is manifested in scanning
tunneling spectroscopy. Starting from the bonding--antibonding band
structure and the momentum-dependent gaps obtained from the
triplon-mediated pairing model, we calculate the tunneling spectrum by
including the orbital composition of the $\alpha$ and $\beta$ bands.
The larger-DOS $\beta$ band produces the stronger lower-energy coherence
feature associated with $\Delta_\beta$, whereas the smaller-DOS
$\alpha$ band gives the weaker higher-energy feature associated with
$\Delta_\alpha> \Delta_\beta$. 
In addition, the
relative intensity of the two coherence features depends strongly on
orbital-selective tunneling into the $d_{x^2-y^2}$ and
$d_{3z^2-r^2}$ components. Namely, if the $\alpha$ band contains a larger (smaller) 
$d_{3z^2-r^2}$ admixture, preferential tunneling into this orbital would 
enhance (reduce) the relative visibility of the higher-energy $\alpha$ feature. 
These results connect the characteristic gap--DOS hierarchy of the
triplon-mediated interband pairing state with the observed tunneling
line shape.

The paper is organized as follows: Section II discusses a general formalism for calculation of the tunneling spectrum. Sections III and IV
introduce the electronic model and pairing gap structure used in calculations of the tunneling spectra in bilayer nickelates.
Section V presents our main results, addressing STM spectra and dependence of their lineshapes on various parameters. Section VI concludes the paper.

\section{II. Tunneling spectrum}
\label{eq:STM1}

In the weak-tunneling limit, the differential conductance between a metallic tip and a superconducting sample is determined by the sample electron spectral density and the tunneling matrix elements~\cite{Fischer07}.
 Assuming an approximately constant tip density of states, the differential conductance at bias voltage $V$ can be written as:
\begin{align}
\frac{dI(V)}{dV}
&\propto \frac{d}{dV}
\int_{-\infty}^{+\infty}d\varepsilon\,
[f(\varepsilon)-f(\varepsilon+eV)]
\notag\\
&\quad\times \frac{1}{N_k}
\sum_{\nu,\vc k}
{\mathcal W}_{\nu,\vc k}\,
N_{\mathrm{sc}}^\nu(\varepsilon+eV,\vc k),
\label{eq:Dynes}
\end{align}
where $f(\varepsilon)$ is the Fermi--Dirac distribution function, $\nu$ labels the bands, and $N_k$ is the number of momentum points. The quantity $N_{\mathrm{sc}}^\nu(\omega,\vc k)$ is the momentum-resolved electron spectral density in the superconducting state, and ${\mathcal W}_{\nu,\vc k}$ is the corresponding tunneling weight. The tip DOS and the overall tunneling scale are absorbed into the proportionality constant.

At zero temperature, differentiation with respect to the bias gives the tunneling-weighted spectral density at $\omega=eV$:
\begin{align}
\frac{dI(V)}{dV}
\propto {\mathcal I}(\omega)
=\frac{1}{N_k}\sum_{\nu,\vc k}
{\mathcal W}_{\nu,\vc k}\,
N_{\mathrm{sc}}^\nu(\omega,\vc k).
\label{eq:STMzeroT}
\end{align}
The electron spectral density is related to the retarded Green's function by
\begin{align}
N_{\mathrm{sc}}^\nu(\omega,\vc k)
=-\frac{1}{\pi}\mathrm{Im}\,
G_\nu^R(\omega,\vc k).
\label{eq:spectralSTM}
\end{align}
For a superconducting band with quasiparticle broadening $\Gamma_\nu$, we use
\begin{align}
G_\nu^R(\omega,\vc k)
=\frac{\omega+i\Gamma_\nu+\xi_{\nu\vc k}}
{(\omega+i\Gamma_\nu)^2-\xi_{\nu\vc k}^2
-\Delta_{\nu\vc k}^2},
\label{eq:GreenSTM}
\end{align}
where $\xi_{\nu\vc k}$ is the normal-state band dispersion measured from the Fermi level and $\Delta_{\nu\vc k}$ is the superconducting gap.

Resolving the momentum sum according to the band energy gives:
\begin{align}
{\mathcal I}(\omega)
=-\frac{1}{\pi}\sum_\nu
\int_{-\infty}^{+\infty}d\xi\,N_\nu(\xi)
\times
\left\langle
{\mathcal W}_{\nu,\vc k}\,
\mathrm{Im}\,G_\nu^R(\omega,\vc k)
\right\rangle,
\label{eq:STMenergy}
\end{align}
where the normal-state DOS of band $\nu$ is:
\begin{align}
N_\nu(\xi)=\frac{1}{N_k}\sum_{\vc k}
\delta(\xi-\xi_{\nu\vc k}).
\label{eq:STMnormalDOS}
\end{align}
The brackets in Eq. \eqref{eq:STMenergy} denote a normalized sum over states of band $\nu$, namely,
$\langle F_{\vc k}\rangle
=\sum_{\vc k}\delta(\xi-\xi_{\nu\vc k})F_{\vc k}/
\sum_{\vc k}\delta(\xi-\xi_{\nu\vc k})$.

With $\xi\equiv\xi_{\nu\vc k}$ treated as the integration variable
and $\Delta_{\nu\vc k}$ and $\Gamma_\nu$ held fixed, one arrives at the Dynes formula~\cite{Dyn84}:
\begin{align}
-\frac{1}{\pi}\int_{-\infty}^{+\infty}d\xi\,
\mathrm{Im}\,G_\nu^R(\omega,\vc k)
=
\mathrm{Re}
\frac{\omega+i\Gamma_\nu}
{\sqrt{(\omega+i\Gamma_\nu)^2-\Delta_{\nu\vc k}^2}},
\label{eq:STMDynesIntegral}
\end{align}
where the square root is taken on the retarded branch.

We approximate the tunneling weight by its normalized
Fermi-surface average ${\mathcal W}_\nu$ and neglect its energy
dependence. Taking
$N_\nu(\xi)\simeq N_\nu(\omega)$ over the band-energy range
contributing to the spectral integral at each $\omega$,
we obtain the factorized tunneling spectrum:
\begin{align}
{\mathcal I}(\omega)\simeq
\sum_\nu N_\nu(\omega){\mathcal W}_\nu
\sum_{\vc k}
\mathrm{Re}
\frac{\omega+i\Gamma_\nu}
{\sqrt{(\omega+i\Gamma_\nu)^2-\Delta_{\nu\vc k}^2}}.
\label{eq:STMappro1}
\end{align}
Here the remaining momentum sum is DOS-weighted over the
Fermi surface of each band and normalized to unity. This sum
is the anisotropic Dynes spectral factor, whereas
${\mathcal W}_\nu$ accounts for the orbital selectivity of
the tunneling process.

The orbital-selective weight ${\mathcal W}_\nu$ depends on both
the orbital composition of the band and the relative tunneling
amplitudes into the different orbitals. Consequently, the
relative contributions of the bands to the measured spectrum
are weighted by $N_\nu(\omega){\mathcal W}_\nu$. The superconducting gaps, their momentum
anisotropy, and the quasiparticle broadenings determine the
associated coherence features.

We next specify the band dispersions and orbital compositions
within a two-band model of bilayer nickelates. The dispersions
determine the normal-state DOS $N_\nu(\omega)$, while the orbital
compositions, together with the orbital sensitivity of the tip,
determine the tunneling weights ${\mathcal W}_\nu$.


\section{III. The model and electronic bands}
\label{sec:bandmodel}

We adopt the effective electronic description of Refs.~\cite{Kha26,Liu26}, in which the itinerant states originate predominantly from the $d_{x^2-y^2}$ orbitals and acquire $d_{3z^2-r^2}$ character through interorbital hybridization.
The predominantly $d_{x^2-y^2}$ character of the two Fermi-surface pockets is consistent with ARPES measurements on superconducting bilayer nickelate films~\cite{Sun25b}. Denoting the $d_{x^2-y^2}$ orbital operators in layers $l=1,2$ by $x_{l,\vc k\sigma}$, their even and odd combinations are $\bar\beta=(x_1+x_2)/\sqrt{2}$ and $\bar\alpha=(x_1-x_2)/\sqrt{2}$, respectively. The bars distinguish these unmixed states from the hybridized bands introduced below. The in-plane Hamiltonian is:
\begin{align}
\mathcal H_x
&=\sum_{\vc k\sigma,l}\xi_{x\vc k}^{0}
x_{l,\vc k\sigma}^{\dagger}x_{l,\vc k\sigma}
\notag\\
&=\sum_{\vc k\sigma}\xi_{x\vc k}^{0}
\left(
\bar\alpha_{\vc k\sigma}^{\dagger}\bar\alpha_{\vc k\sigma}
+\bar\beta_{\vc k\sigma}^{\dagger}\bar\beta_{\vc k\sigma}
\right),
\label{eq:xband}
\end{align}
with the common dispersion:
\begin{align}
\xi_{x\vc k}^{0}
=-4\left(t_1\gamma_{1\vc k}
+t_2\gamma_{2\vc k}
+t_3\gamma_{3\vc k}\right)-\mu.
\label{eq:barexi}
\end{align}
Here $t_1$, $t_2$, and $t_3$ are the first-, second-, and third-neighbor in-plane hopping integrals, and $\mu$ is the chemical potential. The lattice harmonics are $\gamma_{1\vc k}=(\cos k_x+\cos k_y)/2$, $\gamma_{2\vc k}=\cos k_x\cos k_y$, and $\gamma_{3\vc k}=(\cos2k_x+\cos2k_y)/2$. At this stage, the bonding and antibonding combinations have identical dispersions.

The $d_{3z^2-r^2}$ sector enters through virtual charge fluctuations. In the orbital-polarized regime considered here, a crystal-field splitting of order $1$~eV favors approximately one $d_{3z^2-r^2}$ electron per Ni, while the remaining fraction of the nominal $1.5$ $e_g$ electrons occupies the itinerant sector~\cite{Bha25,Yi25,Kha26}. The predominantly out-of-plane orientation of the $d_{3z^2-r^2}$ orbitals naturally leads to much stronger interlayer than in-plane overlap, with representative hoppings $t_c\sim0.6$~eV and $t_{ab}\sim t_c/4$. The resulting dominant interlayer exchange $J_c$ binds the two local moments into a singlet~\cite{Kha26,Lab26}.

\begin{figure}
\centering
\includegraphics[width=\columnwidth]{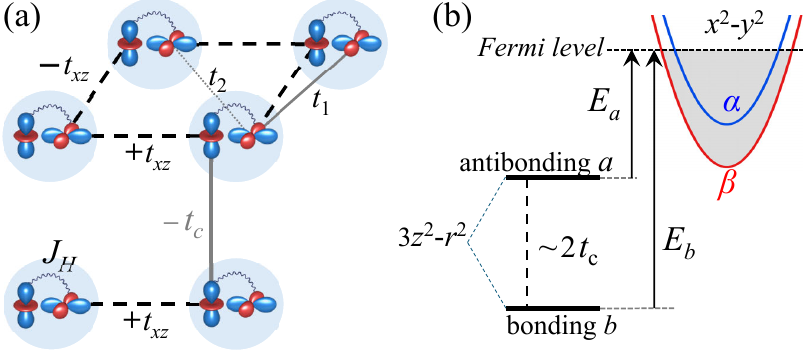}
\caption{Orbital hopping and virtual transitions in the bilayer model.
(a) In-plane interorbital hoppings $\pm t_{xz}$, $d_{x^2-y^2}$ orbital hoppings
$t_1$ and $t_2$, and interlayer $d_{3z^2-r^2}$-orbital hopping $-t_c$.
The wavy lines denote the on-site Hund's coupling $J_H$.
The third-neighbor hopping $t_3$ is not shown.
(b) Virtual transfer of an electron from the interlayer
$d_{3z^2-r^2}$ singlet to the conduction sector leaves a single
$d_{3z^2-r^2}$ electron in a bonding $b$ or antibonding $a$ state.
Their splitting, approximately $2t_c$, produces different excitation
energies $E_b$ and $E_a$ in the two parity channels.
These processes generate both band-dependent energy shifts and
$d_{3z^2-r^2}$-orbital admixture in the conduction states.
The complementary electron-addition processes included in
Eqs.~\eqref{eq:epsilon} and \eqref{eq:WaveFun} are not shown.}
\label{fig:1}
\end{figure}

Virtual hopping processes between local  $d_{3z^2-r^2}$ states and itinerant $d_{x^2-y^2}$ bands modify both the energies and the orbital compositions of the conduction states. The signs of interorbital $t_{xz}$ hoppings on the two in-plane bond directions are opposite, as indicated in Fig.~\ref{fig:1}(a), giving the momentum dependence:
\begin{align}
\eta_{\vc k}=\cos k_x-\cos k_y.
\label{eq:etak}
\end{align}
Denoting the $d_{3z^2-r^2}$ orbital operators by $z_{l,\vc k\sigma}$, we introduce their bonding and antibonding combinations $b=(z_1+z_2)/\sqrt{2}$ and $a=(z_1-z_2)/\sqrt{2}$, respectively. The interorbital hopping then becomes:
\begin{align}
\mathcal H_{xz}
&=2t_{xz}\sum_{\vc k\sigma,l}\eta_{\vc k}
\left(x_{l,\vc k\sigma}^{\dagger}z_{l,\vc k\sigma}
+\mathrm{H.c.}\right)
\notag\\
&=\sum_{\vc k\sigma}V_{\vc k}
\left(
\bar\alpha_{\vc k\sigma}^{\dagger}a_{\vc k\sigma}
+\bar\beta_{\vc k\sigma}^{\dagger}b_{\vc k\sigma}
+\mathrm{H.c.}
\right).
\label{eq:Hxz}
\end{align}
Layer parity therefore separates the hybridization into the $\bar\alpha$--$a$ and $\bar\beta$--$b$ channels. Matrix element 
$V_{\vc k}=2t_{xz}\eta_{\vc k}$, where $ t_{xz}\simeq\frac{\sqrt 3}{4}t_c$.

The two channels have different excitation energies because the $d_{3z^2-r^2}$ bonding and antibonding states are split by the large interlayer hopping. Figure~\ref{fig:1}(b) illustrates these intermediate states reached by transferring an electron from the $d_{3z^2-r^2}$ singlet to the conduction sector. Denoting the corresponding positive excitation energies by $E_a$ and $E_b$, the second-order corrections are $\delta\xi_{\alpha\vc k}=\epsilon_\alpha\eta_{\vc k}^2$ and $\delta\xi_{\beta\vc k}=\epsilon_\beta\eta_{\vc k}^2$, with:
\begin{align}
\epsilon_\alpha
&=4t_{xz}^2\left(\frac{1}{E_a}-\frac{1}{U-E_a}\right),
\notag\\
\epsilon_\beta
&=4t_{xz}^2\left(\frac{1}{E_b}-\frac{1}{U-E_b}\right).
\label{eq:epsilon}
\end{align}
Here $U$ is the on-site Hubbard repulsion associated with double occupancy of a $d_{3z^2-r^2}$ orbital. The electron-removal and electron-addition excitation energies are $E_{a/b}$ and $U-E_{a/b}$, respectively. The unequal corrections to $\alpha$ and $\beta$ bands lift the degeneracy of the $\bar\alpha$ and $\bar\beta$ states.

The resulting conduction Hamiltonian is:
\begin{align}
\mathcal H_c
=\sum_{\vc k\sigma}
\left(
\xi_{\alpha\vc k}\alpha_{\vc k\sigma}^{\dagger}\alpha_{\vc k\sigma}
+\xi_{\beta\vc k}\beta_{\vc k\sigma}^{\dagger}\beta_{\vc k\sigma}
\right),
\label{eq:band}
\end{align}
where:
\begin{align}
\xi_{\alpha/\beta,\vc k}
=-4\left(t_1\gamma_{1\vc k}
+t_2\gamma_{2\vc k}
+t_3\gamma_{3\vc k}\right)
+\epsilon_{\alpha/\beta}\eta_{\vc k}^{2}-\mu.
\label{eq:xi}
\end{align}
The in-plane hoppings determine the common part of the dispersion, whereas $\epsilon_\alpha-\epsilon_\beta$ controls the momentum-dependent bilayer splitting.

Virtual hopping between the itinerant and localized orbitals modify also the wavefunctions, resulting in the admixture of the $d_{3z^2-r^2}$ states into conduction bands:   
\begin{align}
|\alpha\rangle
&=\frac{1}{A_{\alpha,\vc k}}\left[|\bar\alpha\rangle+
\frac{V_{\vc k}}{E_a}\;|a\rangle
-\frac{V_{\vc k}}{U-E_a}\;|\tilde a\rangle\right]\!,
\notag\\
|\beta\rangle
&=\frac{1}{A_{\beta,\vc k}}\left[|\bar\beta\rangle+
\frac{V_{\vc k}}{E_b}\;|b\rangle
-\frac{V_{\vc k}}{U-E_b}\;|\tilde b\rangle\right].
\label{eq:WaveFun}
\end{align}
Here, $A_{\alpha,\vc k}$ and $A_{\beta,\vc k}$ are the normalization factors; the $|a \rangle$ ($|b \rangle$) and $|\tilde a\rangle $($| \tilde b \rangle$) terms originate from the electron-removal and electron-addition processes, with the corresponding excitation energies $E_{a/b}$ and $U-E_{a/b}$. The matrix element $V_{\vc k} \propto \cos k_x -\cos k_y$ preserves the $d_{x^2-y^2}$ symmetry of the bands and vanishes along the zone diagonals. 

From Eqs.~\eqref{eq:WaveFun}, the $d_{3z^2-r^2}$-orbital weights $p_{\alpha,\vc k}^{z}$ and $p_{\beta,\vc k}^{z}$ in the conduction band wavefunctions follow as   
\begin{alignat}{3}
p_{\alpha,\vc k}^{z} &=\frac{\Lambda_{\alpha,\vc k}} {1+\Lambda_{\alpha,\vc k}},
\ & \
\Lambda_{\alpha,\vc k} &= V^2_{\vc k} \left[\frac{1}{E^2_a} + \frac{1}{(U-E_a)^2}\right],       
\notag\\
p_{\beta,\vc k}^{z} &=\frac{\Lambda_{\beta,\vc k}} {1+\Lambda_{\beta,\vc k}},
&
\Lambda_{\beta,\vc k} &= V^2_{\vc k} \left[ \frac{1}{E^2_b} + \frac{1}{(U-E_b)^2}\right]. 
\label{eq:orbitalprobabilities}
\end{alignat}
The planar $d_{x^2-y^2}$ orbital weights are given by $p_{\nu,\vc k}^{x}=1-p_{\nu,\vc k}^{z}$, where $\nu=\alpha,\beta$. 

Figure~\ref{fig:2}(a) illustrates variation of the $d_{3z^2-r^2}$-orbital weights along the $\alpha$ and $\beta$ Fermi surfaces, calculated using a representative parameters $t_{xz}=\sqrt{3}t_c/4$ with $t_c=0.6$~eV, excitation energies $E_a= 0.6$~eV,  $E_b=1.5$~eV, and $U=5$~eV. For this parameter set, we find that the $\alpha$ and $\beta$ Fermi surfaces have a comparable $d_{3z^2-r^2}$ orbital weights. The smaller $E_a$ enhances the $d_{3z^2-r^2}$ admixture in the $\alpha$ band, but this tendency is compensated by large matrix element product 
$V_{\vc k}^2 \propto \eta_{\vc k}^2$ near the zone boundary for the $\beta$ band; in addition, the electron-addition contribution $\propto 1/(U-E_b)^2$ is larger for the $\beta$ band. From Eqs.~\eqref{eq:epsilon}, 
we obtain $\epsilon_\alpha \simeq 0.4$~eV and $\epsilon_\beta \simeq 0.1$~eV, which enter in Eq.~\eqref{eq:xi} and determine the bilayer splitting and Fermi surfaces shapes. Variations of $E_a$, $E_b$, and $U$ modify the $d_{3z^2-r^2}$-orbital weights $p_{\alpha,\vc k}^{z}$ and $p_{\beta,\vc k}^{z}$, but they remain of the same order as long as the dispersions and Fermi surface shapes are similar to those presented in Fig.~\ref{fig:2}. The band dispersions determine $N_\nu(\omega)$ through Eq.~\eqref{eq:STMnormalDOS}, while $p_{\nu,\vc k}^{x,z}$ given by Eqs.~\eqref{eq:orbitalprobabilities} enter the orbital-selective tunneling weights $\mathcal W$ [see Eq.~\eqref{eq:Wr} below].


\section{IV. Superconducting Gap Structure}
\label{sec:SCstate}

The superconducting input is taken from the singlet--triplet pairing framework developed in Refs.~\cite{Kha26,Liu26}. In its bilayer realization, exchange of interlayer triplons couples the bonding and antibonding conduction bands and produces an $s_\pm$ state~\cite{Kha26,Liu26}. The tunneling spectra considered here depend on the gap magnitudes rather than their relative sign. We therefore use $\Delta_\alpha$ and $\Delta_\beta$ below for the positive gap magnitudes $|\Delta_{\nu  \vc k}|$ along the diagonal directions $k_x=k_y$.

\begin{figure}
\centering
\includegraphics[width=\columnwidth]{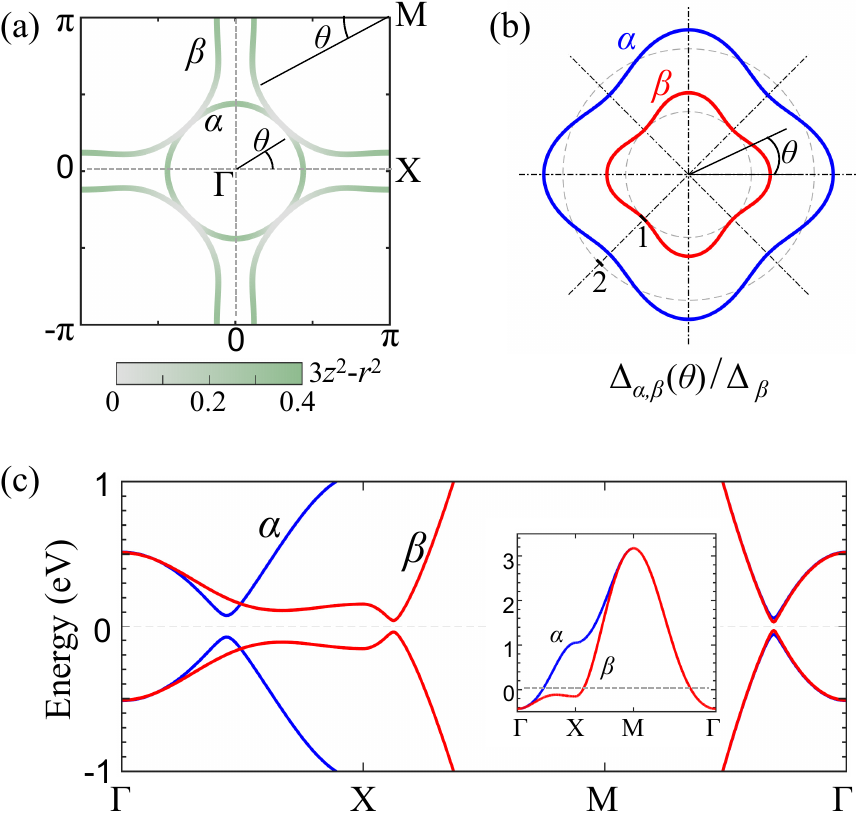}
\caption{Electronic structure and superconducting gaps.
(a) Fermi surfaces of the antibonding $\alpha$ and bonding $\beta$
bands, colored by the $d_{3z^2-r^2}$ orbital weight.
The angles $\theta$ are measured relative to $\Gamma$ and $M$
for the $\alpha$ and $\beta$ pockets, respectively.
(b) Gap magnitudes on the two Fermi surfaces, normalized by the
diagonal $\beta$-band gap $\Delta_\beta$.
Both gaps are nodeless and fourfold anisotropic.
Only their magnitudes are shown; the relative sign of the
$s_\pm$ state is not displayed.
(c) Bogoliubov dispersions $\pm E_{\alpha\vc k}$ (blue) and
$\pm E_{\beta\vc k}$ (red) along
$\Gamma$--$X$--$M$--$\Gamma$.
The inset shows the normal-state dispersions.
The band parameters are $t_1=0.45$~eV, $t_2=-0.23$~eV,
$t_3=0.07$~eV, and $\mu=-0.65$~eV.
The superconducting parameters are $\kappa=0.4$,
$\lambda=0.4$, and $\Omega=280$~meV.}
\label{fig:2}
\end{figure}

The momentum dependence obtained in Ref.~\cite{Liu26} is:
\begin{align}
\Delta_{\alpha\vc k}
&=\Delta_\alpha
\left[1+\frac{\widetilde N_\beta}{N_\beta}
\kappa^2\eta_{\vc k}^{2}\right],
\notag\\
\Delta_{\beta\vc k}
&=\Delta_\beta
\left[1+\frac{\widetilde N_\alpha}{N_\alpha}
\kappa^2\eta_{\vc k}^{2}\right].
\label{eq:gap3}
\end{align}
Here $N_\nu=N_\nu(0)$ is the normal-state DOS at the Fermi level,
and its $\eta_{\vc k}^{2}$-weighted counterpart is $
\widetilde N_\nu
=\frac{1}{N_k}\sum_{\vc k}
\eta_{\vc k}^{2}\delta(\xi_{\nu\vc k}) $.
The dimensionless parameter
$\kappa^2=J_{\mathrm K}^{a}J_{\mathrm K}^{b}/J_{\mathrm H}^{2}$
measures the contribution of the momentum-dependent inter-site Kondo 
exchange relative to the on-site Hund's coupling.
The exchange amplitudes $J_{\mathrm K}^{a,b}$ refer to the two parity channels introduced in Ref.~\cite{Liu26}: 
\begin{align}
	J_{\mathrm K}^a &=   4 t_{xz}^2 \big(\frac{1}{E_a} + \frac{1}{E_a +U} \big), 
	\notag\\
	J_{\mathrm K}^b &=   4 t_{xz}^2 \big(\frac{1}{E_b} + \frac{1}{E_b +U} \big). 
	\label{eq:JK}
\end{align} 

At zero temperature, the gap magnitudes have the
analytical estimates:
\begin{align}
\Delta_\alpha
&\simeq\Delta
\left(\frac{N_\beta}{N_\alpha}\right)^{\frac{1}{2(2-\lambda)}},
\notag\\
\Delta_\beta
&\simeq\Delta
\left(\frac{N_\alpha}{N_\beta}\right)^{\frac{1}{2(2-\lambda)}},
\label{eq:Dab}
\end{align}
where $\Delta\simeq2\Omega\exp(-1/\lambda)$,
$\lambda=V\sqrt{N_\alpha N_\beta}$, and $V$ denotes the interband
pairing strength. The cutoff $\Omega$ is set by the triplon energy
scale, $\Omega\sim J_c$. These estimates apply in the regime
$\lambda\ln(\Delta_\alpha/\Delta_\beta)<2$~\cite{Liu26}.
They place the larger gap on the smaller-DOS band:
$\Delta_\alpha>\Delta_\beta$ for $N_\beta>N_\alpha$.

The gap functions are nodeless and have fourfold anisotropy,
as shown in Fig.~\ref{fig:2}(b).
Their diagonal values provide the minimum gap scales in
Eq.~\eqref{eq:gap3}, while the positive $\eta_{\vc k}^{2}$
terms increase the gaps away from the diagonals.
The corresponding Bogoliubov energies are:
\begin{align}
E_{\nu\vc k}
=\sqrt{\xi_{\nu\vc k}^{2}+\Delta_{\nu\vc k}^{2}},
\label{eq:Bogoliubov}
\end{align}
and are plotted in Fig.~\ref{fig:2}(c).

\section{V. Tunneling spectrum in bilayer nickelates: Pairing gaps and spectral weights}
\label{eq:STM}

\begin{figure}
\centering
\includegraphics[width=7.5 cm]{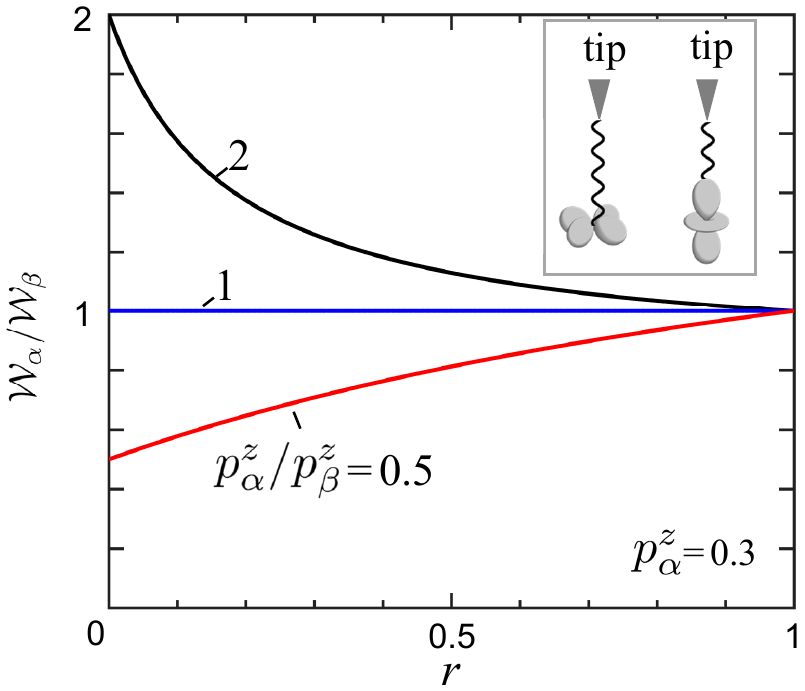}
\caption{Relative tunneling weight
${\mathcal W}_\alpha/{\mathcal W}_\beta$
as a function of the orbital sensitivity
$r=I_{x^2-y^2}/I_{z^2}$.
The $d_{3z^2-r^2}$-orbital weight of
$\alpha$-band is fixed at
$p_\alpha^z=0.3$, while $p_\alpha^z/p_\beta^z=2$ (black),
$1$ (blue), and $0.5$ (red).
The weights are calculated from
${\mathcal W}_\nu=r+(1-r)p_\nu^z$.
All curves reach unity at $r=1$.
The inset illustrates the different tunneling channels
into the planar $d_{x^2-y^2}$ and axial $d_{3z^2-r^2}$ orbital components.}
\label{fig:3}
\end{figure}

For the $\alpha$ and $\beta$ bands of bilayer nickelates,
Eq.~\eqref{eq:STMappro1} becomes:
\begin{align}
{\mathcal I}(\omega)
&\simeq N_\alpha {\mathcal W}_\alpha
\sum_{\vc k}\mathrm{Re}
\frac{\omega+i\Gamma_\alpha}
{\sqrt{(\omega+i\Gamma_\alpha)^2-\Delta_{\alpha\vc k}^2}}
\notag\\
&+N_\beta {\mathcal W}_\beta
\sum_{\vc k}\mathrm{Re}
\frac{\omega+i\Gamma_\beta}
{\sqrt{(\omega+i\Gamma_\beta)^2-\Delta_{\beta\vc k}^2}}.
\label{eq:STMappro}
\end{align}
The contributions of the two bands are weighted by
$N_\alpha {\mathcal W}_\alpha$ and
$N_\beta{\mathcal W}_\beta$, respectively. 

As illustrated in the inset of Fig.~\ref{fig:3}, the
$d_{3z^2-r^2}$ orbital has lobes extending along the surface
normal toward the STM tip, whereas the $d_{x^2-y^2}$ orbital
has its lobes oriented within the plane.
The resulting difference in spatial overlap with the tip
gives rise to orbital-dependent tunneling matrix elements.
We parametrize the relative tunneling sensitivity by:
\begin{align}
r=\frac{I_{x^2-y^2}}{I_{z^2}},
\label{eq:r}
\end{align}
where $I_{x^2-y^2}$ and $I_{z^2}$ are the tunneling intensity
coefficients for the planar $d_{x^2-y^2}$ and axial $d_{3z^2-r^2}$ orbital channels,
respectively. The overall factor $I_{z^2}$ is absorbed
into the conductance scale.
Significance of the preferential tunneling into the $d_{3z^2-r^2}$ orbital
at larger tip heights has been pointed out earlier in
Wannier-based continuum calculations of bilayer
nickelates~\cite{Sch26}.

In an orbital-diagonal tunneling model, the band-averaged tunneling weight is defined as:
\begin{align}
{\mathcal W}_{\nu}
\equiv r\,p_{\nu}^{x}+p_{\nu}^{z} =r+(1-r)p_\nu^{z}, 
\label{eq:Wr}
\end{align}
where  $p_\nu^{z}$ is the normalized DOS-weighted average of
$p_{\nu,\vc k}^{z}$ over the corresponding Fermi surface.
This expression adds the two orbital contributions at the
intensity level. The range $0\leq r\leq1$ considered below
interpolates between preferential tunneling into the axial $d_{3z^2-r^2}$
component and equal sensitivity to the two orbitals.

The relative band weight is therefore:
\begin{align}
\frac{{\mathcal W}_\alpha}{{\mathcal W}_\beta}
=\frac{r+(1-r)p_\alpha^{z}}
{r+(1-r)p_\beta^{z}}.
\label{eq:Wratio}
\end{align}
For $r=1$, both weights equal unity, irrespective of the
orbital compositions. For $r<1$, the band with the larger
axial $d_{3z^2-r^2}$-orbital component is preferentially weighted.

Figure~\ref{fig:3} shows this dependence for $p_\alpha^{z}=0.3$
and $p_\alpha^{z}/p_\beta^{z}=2$, $1$, and $0.5$.
These cases compare the two possible orbital hierarchies
and the equal-weight limit. When $p_\alpha^{z}>p_\beta^{z}$,
reducing $r$ enhances the $\alpha$ contribution relative to
the $\beta$ contribution; the trend is reversed when
$p_\alpha^{z}<p_\beta^{z}$.
The three ratios are comparison parameters, rather than
three outputs of a single fixed band structure.
The electronic structure in Fig.~\ref{fig:2}(a) corresponds
to the first ordering $p_\alpha^{z} \simeq p_\beta^{z}$. 

\begin{figure}
\centering
\includegraphics[width=\columnwidth]{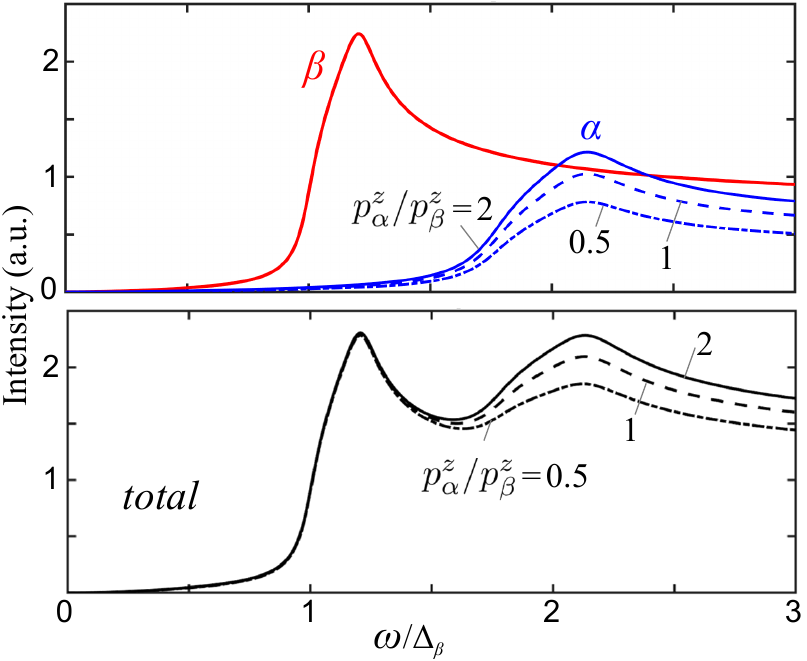}
\caption{Effect of orbital-selective tunneling on the superconducting
spectrum for $\Delta_\alpha>\Delta_\beta$.
Upper panel: band-resolved $\alpha$ (blue) and $\beta$ (red)
contributions. Lower panel: their sum (black).
Solid, dashed, and dash-dotted lines correspond to
$p_\alpha^z/p_\beta^z=2$, $1$, and $0.5$, respectively, at
$r=0.4$ and $p_\alpha^z=0.3$.
The resulting tunneling-weight ratios are
${\mathcal W}_\alpha/{\mathcal W}_\beta
=1.184$, $1$, and $0.763$.
The  DOS prefactors satisfy $N_\beta/N_\alpha=2$.
The gap functions and their parameters are the same as in Fig.~\ref{fig:2}.
Tunneling weights are expressed relative to
${\mathcal W}_\beta$, leaving the $\beta$ contribution fixed.
Energy is normalized by the diagonal gap $\Delta_\beta$. The energy-dependent quasiparticle broadening is parametrized as 
$\Gamma_\nu(\omega)=\Gamma_\nu \frac{2}{\pi} \arctan(\frac{2\omega}{\Delta_\nu})^2$ with $(\Gamma_\alpha, \Gamma_\beta)=(5,2)$~meV for all cases.}
\label{fig:4}
\end{figure}

The consequences for the superconducting spectrum are examined
in Fig.~\ref{fig:4}. We fix $r=0.4$ and $p_\alpha^{z}=0.3$,
and vary $p_\alpha^{z}/p_\beta^{z}$ through the same three values.
The gap functions and band dispersions are held fixed throughout
this comparison. The band-resolved contributions are shown
in the upper panel of Fig.~\ref{fig:4}.
The larger-DOS $\beta$ band produces the prominent lower-energy
coherence feature, whereas the larger-gap $\alpha$ band produces
a weaker feature at higher energies.
For comparison, the $\beta$-peak height is held fixed across
the three cases, highlighting how the relative
$d_{3z^2-r^2}$ orbital weights affect the tunneling spectrum.

The lower panel of Fig.~\ref{fig:4} shows the total tunneling
spectra obtained by summing the contributions from the two bands.
The higher-energy feature contains both the $\alpha$ coherence
peak and the remaining $\beta$-band continuum.
Its height therefore cannot be identified with the
$\alpha$-band peak height alone.
In particular, the higher-energy maximum of the total spectrum
can become comparable to the lower-energy maximum even when
the isolated $\alpha$ contribution is weaker, as illustrated by the curve for $p_\alpha^{z}/p_\beta^{z}=2$.
In addition, the gap anisotropy in Eq.~\eqref{eq:gap3} can
produce shoulders or changes in slope on the low-energy
flanks of the peaks, as seen in Fig.~\ref{fig:4}.

\begin{figure}
\centering
\includegraphics[width=\columnwidth]{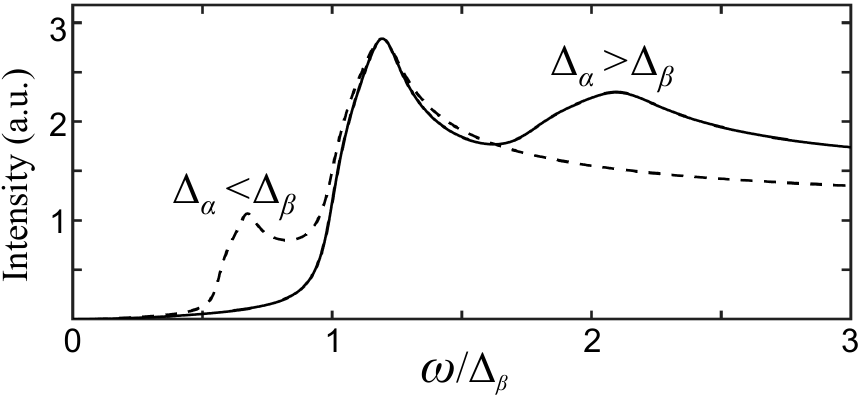}
\caption{
Gap-hierarchy comparison at fixed $\beta$ gap. The solid curve presents the tunneling spectrum following from our model, with a gap relation $\Delta_\alpha>\Delta_\beta$.
The dashed curve shows the expected spectrum in the opposite case, when the $\alpha$ peak lies below the $\beta$ gap. The band dispersions, orbital weights, and gap anisotropies are taken identical in both cases, and calculated using $r=0.4$, $p_\alpha^z=0.3$, $p_\alpha^z/p_\beta^z=1$, and DOS ratio of $N_\beta/N_\alpha=2.5$.
}
\label{fig:5}
\end{figure}

The spectra discussed above correspond to the gap hierarchy $\Delta_\alpha>\Delta_\beta$ obtained in the present triplon-mediated pairing model. Other theoretical studies predict a contrasting gap structure, with a smaller characteristic gap on the $\alpha$ sheet and strongly suppressed or even vanishing gaps at certain momenta (see, e.g., Refs.~\cite{Qiu26,Wat26}).

Figure~\ref{fig:5} compares the tunneling signatures of the two gap hierarchies using the same normal-state bands and tunneling weights. For $\Delta_\alpha>\Delta_\beta$  (solid line), as obtained in the present model, the larger-DOS $\beta$ band produces a prominent lower-energy coherence peak, while the weak $\alpha$ feature appears at higher energies on top of the $\beta$-band continuum. For $\Delta_\alpha<\Delta_\beta$ (dashed line), the smaller-DOS $\alpha$ band produces a weak lower-energy structure below the main $\beta$ peak. 
Reversing the gap hierarchy therefore changes the lower-energy structure from a prominent $\beta$-band peak to a weak $\alpha$-band feature. This contrast provides a spectroscopic criterion for distinguishing the gap hierarchies predicted by different pairing scenarios.

Using the band dispersions in Fig.~\ref{fig:2}, we obtain
the Fermi-level DOS ratio $N_\beta/N_\alpha=2.53$.
For $\lambda=0.4$ and $\Omega=280$~meV, numerical solution
of the coupled logarithmic gap equations~\cite{Liu26}
gives the diagonal gap amplitudes
$\Delta_\alpha\simeq60$~meV and $\Delta_\beta\simeq34$~meV.
The gap anisotropy follows from Eq.~\eqref{eq:gap3} with $\kappa=0.4$.
The Fermi-surface-averaged orbital probabilities obtained from Eq.~\eqref{eq:orbitalprobabilities} are
$p_\alpha^z\simeq0.18$ and $p_\beta^z\simeq0.19$, giving the averaged tunneling-weight ratio
${\mathcal W}_\alpha\simeq{\mathcal W}_\beta$ for $r=0.4$.

\begin{figure}
\centering
\includegraphics[width=\columnwidth]{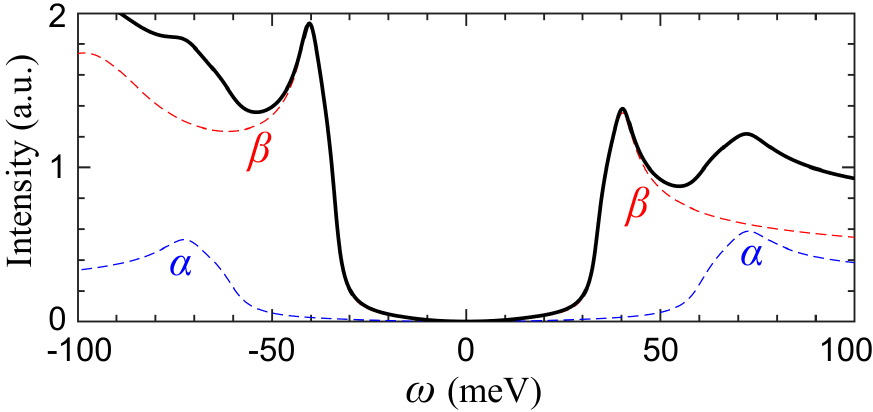}
\caption{Superconducting tunneling spectra calculated from
Eq.~\eqref{eq:STMappro}, using the band parameters of
Fig.~\ref{fig:2} with $\Omega=280$~meV, $\lambda=0.4$,
and $\kappa=0.4$.
Dashed lines show the $\alpha$- and $\beta$-band contributions to the spectrum. 
The particle--hole asymmetry originates primarily from the enhanced normal-state DOS of the $\beta$ band below
the Fermi level. 
}
\label{fig:6}
\end{figure}

The tunneling spectrum calculated with this parameter set is shown in Fig.~\ref{fig:6}.
The $\beta$ band produces the dominant coherence peak
near $40$~meV, while the $\alpha$ band contributes a weaker
feature near $70$~meV.
The latter is superimposed on the $\beta$-band continuum,
making the higher-energy maximum of the total spectrum
comparable to the lower-energy maximum despite the weaker
$\alpha$-band contribution. The spectrum exhibits a pronounced particle-hole
asymmetry. As can be inferred from the normal-state
dispersions in the inset of Fig.~\ref{fig:2}(c), the
relatively flat $\beta$-band below the Fermi level gives rise to a large DOS at negative energies, resulting in 
a stronger $\beta$-band coherence peak at negative bias.

A common feature of the recent STM measurements on bilayer nickelate films~\cite{Fan26,Wan26,Lia26} is the U-shaped tunneling spectrum, consistent with the nodeless superconducting gaps predicted by our model in Fig.~\ref{fig:2}(b). In particular, the spectrum reported by Liang \emph{et al.}~\cite{Lia26} closely resembles our calculated spectrum in Fig.~\ref{fig:6}. The experimentally observed coherence peak at $42$~meV agrees well with our calculated $\beta$-band peak near $40$~meV. The experimental spectra in Ref.~\cite{Lia26} also exhibit a broad structure at higher energies, which in our model originates from the larger-gap $\alpha$ contribution superimposed on the $\beta$-band continuum. The characteristic two-peak structure is observed by Fan \emph{et al}.~\cite{Fan26} and Wang \emph{et al}.~\cite{Wan26} as well, albeit with a smaller energy scales; the latter possibly reflects sample-dependent variations in the superconducting properties.

An important aspect of our theory is the momentum dependence of the superconducting gaps. For the parameters used in Fig.~\ref{fig:6}, the gap magnitudes vary from approximately $34$ to $40$~meV on the $\beta$ Fermi surface and from $60$ to $72$~meV on the $\alpha$ Fermi surface. Consequently, each band contributes to the coherence feature over a finite energy range, rather than at a single gap energy. This intrinsic gap anisotropy should also be taken into account when interpreting the spectral structures observed in STM measurements.

\section{VI. Conclusions}
We have studied orbital-selective tunneling spectra of bilayer nickelate superconductors within the triplon-mediated interband pairing model. The band densities of states, orbital compositions, and momentum-dependent superconducting gaps jointly determine the tunneling spectral line shape. In our interband pairing scenario, the smaller gap resides on the larger-DOS $\beta$ band, giving rise to a prominent lower-energy coherence peak. In contrast, the models with a reversed gap hierarchy $\Delta_\alpha<\Delta_\beta$ would yield a weak lower-energy feature originating from the smaller-DOS $\alpha$ band. The relative intensities of the two coherence features are further controlled by orbital-selective tunneling into the $d_{x^2-y^2}$ and $d_{3z^2-r^2}$ components. 
Altogether, these results provide a physical basis for interpreting the experimentally observed tunneling spectra and suggest a spectroscopic means of distinguishing different pairing scenarios.

\section{Acknowledgements}
We thank I. M. Eremin, H.-H. Wen, J. Wang, and B.~Keimer for useful discussions.
The project is supported by the National Natural Science Foundation of China under Grant No.~12574066 and No.~12374041, the National Key R\&D Program of
China (2022YFA1403700), the Fundamental Research Funds for the Central Universities under Grant No.~KG202501, and the Basic Research Program of Jiangsu (Grant No. BK20263017). 
G.~Kh. acknowledges support from the European Research Council under Advanced Grant No.~101141844 (SpecTera).

{\it Data availability}.---
The data supporting the findings of this study are available from the corresponding author upon reasonable request.

\bibliographystyle{apsrev4-2}

\end{document}